\documentclass[conference,a4paper]{IEEEtran}

\usepackage{epsf,cite,latexsym,amsmath, url}
\usepackage{graphicx}
\usepackage{color}
\usepackage{pifont}
\usepackage{multirow}
\usepackage{amsfonts, amssymb}
\usepackage{array}
\usepackage{setspace}
\newcolumntype{L}[1]{>{\raggedright\let\newline\\\arraybackslash\hspace{0pt}}m{#1}}
\newcolumntype{C}[1]{>{\centering\let\newline\\\arraybackslash\hspace{0pt}}m{#1}}
\newcolumntype{R}[1]{>{\raggedleft\let\newline\\\arraybackslash\hspace{0pt}}m{#1}}
\newcolumntype{Z}[1]{>{\centering\arraybackslash}X}

\usepackage[linesnumbered,ruled,vlined]{algorithm2e}
\usepackage[noend]{algpseudocode}
\usepackage{booktabs}
\usepackage{array}
\newcolumntype{P}[1]{>{\centering\arraybackslash}p{#1}}
\usepackage[capitalise]{cleveref}
\usepackage{setspace, siunitx}
\usepackage[T1]{fontenc}
\usepackage{tabularx}
\usepackage{siunitx}
\usepackage{cleveref}
\crefname{figure}{Fig.}{Figs.}
\Crefname{figure}{Figure}{Figures}

\begin{document}

\title{Post-Synthesis Clock-Constraint Repair\\Using an LLM Agent}

\author{
\IEEEauthorblockN{Geuna Chang\IEEEauthorrefmark{1},
Sohee Son\IEEEauthorrefmark{1},
Min Kim,
and Youngsoo Shin}
\IEEEauthorblockA{Korea Advanced Institute of Science and Technology (KAIST), Daejeon, Republic of Korea\\
Email: \{chang8642, ssohee.son, m.kim\}@kaist.ac.kr, youngsoo@kaist.edu}
}

\maketitle

{\renewcommand{\thefootnote}{\fnsymbol{footnote}}
\footnotetext[1]{These authors contributed equally to this work.}}

\begin{abstract}

Clock constraints are repeatedly revised throughout the implementation flow, and incorrect or missing constraints can cause incorrect timing analysis. STA sanity check is a tool to report many of the constraint errors from SDC input. However, repairing these errors is a challenge because the reported errors rarely identify the root cause; designers often trace the clock paths manually. Moreover, repairs should be consistent with the design specification.

We propose an LLM agent for automatic clock-constraint repair. The agent consists of an open-source LLM, which we target to train, and a number of custom tools for specification search, running STA functions, and SDC update. To train the agent LLM, we prepare an initial error-free SDC from a netlist and generate the natural language specification from such SDC. We intentionally inject some defects into the SDC, which, together with the netlist and specification, becomes a target for repair. We then drive the proposed agent with GPT-5.4 to generate golden repair histories for supervised fine-tuning (SFT) of the open-source LLM. After SFT, we further train the LLM with reinforcement learning (RL) to increase the number of repairs that are both error-free and consistent with the specification. Across 99 defective SDCs, the agent repairs 84 to pass the SDC sanity check and 72 to also satisfy the specification.

\end{abstract}


\section{Introduction}\label{sec1}

Synopsys design constraints (SDC) is a set of Tcl commands that drives synthesis and static timing analysis (STA). Clock constraints, in particular, are an essential part of SDC. They define primary- and generated-clocks, declare asynchronous or exclusive clocks, and disable timing arcs in feedback loops of clock-generation circuitry. They also set clock-mux select pins to constant values to choose a particular clock for timing analysis. Incorrect or missing clock constraints can cause timing paths to be analyzed with incorrect requirements or to be excluded from analysis.

\begin{figure}[t]
    \centering
    \includegraphics[scale=0.8]{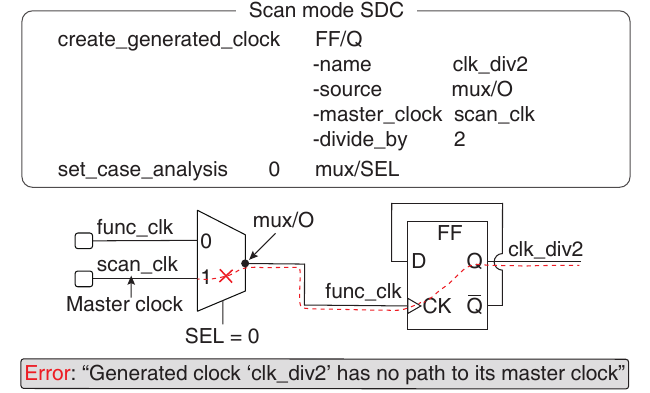}
    \caption{An example of SDC constraint error.}
    \label{fig1}
\end{figure}

An SDC sanity check is a review of SDC to verify the correctness of constraints. Most STA tools~\cite{pt,tempus} provide commands for sanity check such as \texttt{check\_timing}. SDC constraint errors reported by the sanity check should be fixed before synthesis and STA are performed. \cref{fig1} shows one such error. A clock \texttt{clk\_div2} is defined with \texttt{scan\_clk} as its master clock. A command \texttt{set\_case\_analysis} is used to force a pin to a constant value, usually for assuming some operating mode such as scan or functional; in this example, \texttt{mux/SEL} is set to 0. The sanity check reports that \texttt{clk\_div2} has no path to its master clock.

SDC sanity check and correction are repeated throughout synthesis and implementation~\cite{sdc_book}. Changes in clock paths and design hierarchy may introduce new constraint errors; DFT insertion introduces additional test modes, such as scan shift and capture, requiring new mode-specific SDCs or revisions to existing ones. Integrating block-level SDCs into a top-level SDC can also yield a number of SDC constraint errors.

\subsection{Motivation}\label{sec1.A}
Repairing clock constraints is not straightforward. First, an error does not reveal its root cause. The message in \cref{fig1} indicates that \texttt{clk\_div2} has no valid path to its master clock, but it does not identify where the path terminates (in this case, at the multiplexer). A designer should iteratively trace the clock path and identify the root cause. Second, eliminating an error alone does not guarantee a desirable repair. In \cref{fig1}, the error can be cleared either by setting \texttt{mux/SEL} to 1 or by changing the master clock to \texttt{func\_clk}. However, the appropriate choice should be guided by the design specification. In this case, setting \texttt{mux/SEL} to 1 is the preferable correction because the circuit operates in scan mode. 

A commercial constraint-analysis tool~\cite{tcm} reports potentially problematic conditions, such as an endpoint without a clock or a case-analysis setting that blocks clock propagation. But error correction is mostly a manual process performed by designers. 

Previous works mainly address SDC generation and verification at the RTL stage. LLM agents have been used to extract timing requirements from specifications and RTL and generate SDCs with retrieval-augmented generation (RAG)~\cite{LLM4SDC}, while timing exceptions have been formally verified and failures further analyzed using Verilog simulation~\cite{dvcon_veri}. Neither existing tools nor prior works address automatic repair of SDC constraint errors after synthesis.

\begin{figure}[t]
    \centering
    \includegraphics[scale=0.8]{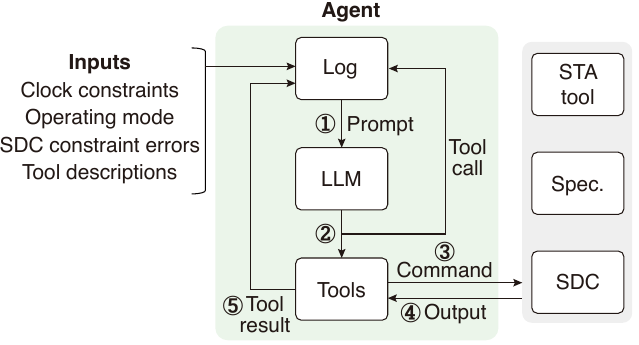}
    \caption{Proposed agent for clock-constraint repair.}
    \label{fig2:agent}
\end{figure}

\subsection{Proposed Approach}\label{sec1.B}

We propose an LLM agent for post-synthesis clock-constraint repair, as shown in \cref{fig2:agent}. A key feature of the agent is its iterative use of tools for clock-path tracing, sanity checking, SDC modification, and specification retrieval until all SDC constraint errors are resolved.

The agent takes as input the defective clock constraints, the target operating mode of the SDC, the constraint errors, and descriptions of the available tools. The log begins with these inputs, and the LLM prompt is constructed from the log (\ding{172}). Given the prompt, the LLM generates a thought and selects a tool along with its arguments (\ding{173}). The selected tool is then executed (\ding{174}, \ding{175}), and both the LLM output (\ding{173}) and the tool result (\ding{176}) are appended to the log. The updated log is used to construct the next prompt, and this iteration continues until the termination tool is invoked.

Agents powered by commercial LLMs do not always produce repairs that satisfy both the sanity checks and the specifications. Moreover, relying on such models is often undesirable in corporate settings because netlists and specifications constitute proprietary information. 

We train an open-source LLM to drive the proposed agent. The training process teaches the LLM both to diagnose the root causes of SDC constraint errors and to repair them in accordance with the intended clock behavior. Because aligned netlists, clock constraints, and specifications are rarely available, we first derive error-free SDCs from netlists and then generate corresponding specifications using both the netlists and the derived SDCs. We then inject defects into the generated SDCs and use the proposed agent, driven by GPT-5.4~\cite{gpt5.4}, to repair them and generate golden repair histories for supervised fine-tuning (SFT). Because the LLM trained with SFT often produces repairs that pass the sanity check but violate the specifications, we further apply reinforcement learning (RL) to favor specification-consistent repairs.

\section{Agent Design}\label{sec2}

Our repair process targets the eight clock constraints listed in \cref{tab1}. The constraints for timing exceptions such as \path{set_false_path} and \path{set_multicycle_path} are not considered because they are typically validated through functional- or formal- verification at the RTL stage and are rarely modified during synthesis and implementation. We include \path{set_case_analysis} and \path{set_disable_timing} because they may alter clock path and may make a clock definition inconsistent with the clock path, causing the SDC constraint errors targeted in this work.

The tools consist of an SDC-sanity-check tool, 11 STA-query tools, an SDC-repair tool, a specification-search tool, and a termination tool, each implemented as a Python function. The SDC-sanity-check tool and the STA-query tools generate and execute STA commands~\cite{pt}. The former reports SDC constraint errors, whereas the latter retrieve clock, netlist, constraint, and timing-check coverage information, as summarized in \cref{tab2}. Since each query supports numerous options and target objects, the LLM must select the appropriate tool and specify its arguments at every call.

The SDC-repair tool accesses the SDC file and modifies the target clock constraint. 
The specification-search tool finds relevant passages from specifications through retrieval-augmented generation (RAG)~\cite{rag}, since real specifications can span hundreds or thousands of pages while containing only a small amount of clock-related information. Each specification is divided into 256-token chunks and embedded in advance~\cite{bge}, and the tool returns the three chunks whose embeddings are most similar to the query embedding. The termination tool ends the repair process and returns the current SDC.

\begin{table}[t]
\centering
\footnotesize
\setlength{\aboverulesep}{0.3ex}
\setlength{\belowrulesep}{0.3ex}
\renewcommand{\arraystretch}{1.2}
\setlength{\abovecaptionskip}{2pt}
\setlength{\belowcaptionskip}{2pt}
\caption{Clock Constraints for Target Repairs}
\label{tab1}
\begin{tabular}{@{}l>{\raggedright\arraybackslash}p{4.4cm}@{}}
\toprule
Constraint & Function \\
\midrule
\texttt{create\_clock} & Primary-clock definition \\
\texttt{create\_generated\_clock} & Generated-clock definition \\
\texttt{set\_clock\_groups} & Async./exclusive-clock declaration \\
\texttt{set\_case\_analysis} & Pin-value fixing \\
\texttt{set\_disable\_timing} & Timing-arc disabling \\
\texttt{set\_clock\_sense} & Clock-inversion setting \\
\texttt{set\_clock\_latency} & Clock-latency setting \\
\texttt{set\_propagated\_clock} & Propagated-latency setting \\
\bottomrule
\end{tabular}
\end{table}

\begin{table}[t]
\centering
\footnotesize
\setlength{\aboverulesep}{0.3ex}
\setlength{\belowrulesep}{0.3ex}
\setlength{\abovecaptionskip}{2pt}
\setlength{\belowcaptionskip}{2pt}
\caption{STA Query Tools~\cite{pt}}
\label{tab2}
\begin{tabular}{l>{\raggedright\arraybackslash}p{5.3cm}}
\toprule
Queried information & Commands \\
\midrule
Clock & \texttt{report\_clock} \\
\cmidrule{1-2}
Netlist & \texttt{report\_cell}, \texttt{all\_fanin}, \texttt{all\_fanout}, \texttt{get\_attribute}, \texttt{report\_attribute} \\
\cmidrule{1-2}
Constraint & \texttt{report\_case\_analysis}, \texttt{report\_disable\_timing}, \texttt{report\_sense}, \texttt{report\_exceptions} \\
\cmidrule{1-2}
Timing-check coverage & \texttt{report\_analysis\_coverage} \\
\bottomrule
\end{tabular}
\end{table}

\section{Training Data Generation}\label{sec3}

A repair history is the log of a repair, consisting of agent inputs, LLM outputs, and tool-execution results, which together are used to train the LLM. High-quality training requires repair histories whose resulting SDCs can be verified against a correct reference SDC.

\begin{figure}[t]
    \centering
    \includegraphics[scale=0.8]{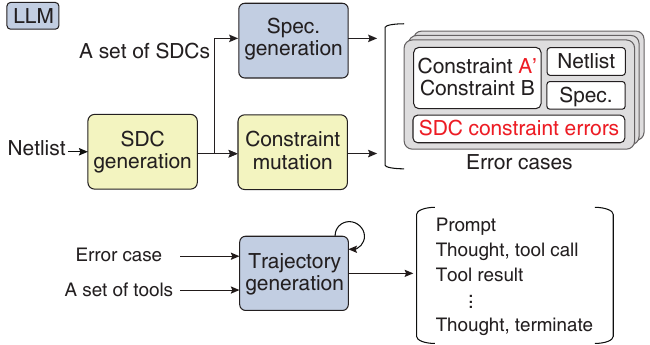}
    \caption{Overall flow of training data generation.}
    \label{fig3}
\end{figure}

We first synthesize publicly available Verilog designs containing clock-generation and clock-control circuitry. Each design is synthesized using an incomplete SDC that defines only the primary clocks; this SDC is used solely to generate the synthesized netlist. As illustrated in \cref{fig3}, the proposed data-generation flow then starts from the resulting netlist. We derive error-free SDCs from the netlist (\cref{sec3.A}) and generate design specifications using both the netlist and the derived SDCs (\cref{sec3.B}). We then inject defects into these SDCs (\cref{sec3.C}). Each defective SDC, together with the netlist and specification, constitutes an error case, whereas the original error-free SDC serves as the reference for validating the repair. Finally, we use GPT-5.4~\cite{gpt5.4} to drive the proposed agent and generate golden repair histories (\cref{sec3.D}).

\subsection{Clock-Constraint Generation}\label{sec3.A}

A netlist alone does not exactly determine all clock constraints, since the active clocks in each operating mode depend on the settings of clock-control signals specified by the design specification. The proposed algorithm therefore enumerates feasible SDCs by either fixing clock-control signals, such as \texttt{mux/SEL} in \cref{fig1}, to each possible value using \path{set_case_analysis}, or leaving them unconstrained. Fixing a signal propagates the selected clock, restricting the SDC to a single operating mode, whereas leaving it unconstrained propagates all input clocks, allowing one SDC to cover multiple modes.

As described in \cref{alg:sdc_generation}, the algorithm starts from an SDC with \texttt{create\_clock} for the primary clocks (Line~1). It then traces each newly defined clock through the clock network, branching the SDC at every clock-control cell encountered by fixing each control value or leaving it unconstrained (Lines~5--8), and adds \texttt{create\_generated\_clock} where a new clock definition is required (Lines~9--11). Since a newly defined clock can introduce additional clock paths, this process repeats until no SDC has an untraced clock (Lines~2--14). \path{set_clock_groups} then declares the input clocks of each unconstrained clock-control cell as logically or physically exclusive, and the other clocks from different primary clocks as asynchronous (Lines~15--18). %

Finally, the remaining constraints are added: \path{set_clock_latency} to each primary clock; \texttt{set\_disable\_timing} to each loop in clock-generation circuitry, such as ring oscillators and PLLs, that the SDC sanity check reports; \path{set_clock_sense} to the output of each pulse generator found by clock-path tracing; and \path{set_propagated_clock} to all clocks (Lines~19--20).

\begin{algorithm}[t]
\caption{SDC generation}
\label{alg:sdc_generation}
\KwIn{netlist}
\KwOut{set of SDCs $\mathcal{S}$}
$\mathcal{S} \leftarrow \{$SDC with \texttt{create\_clock}$\}$\;
\Repeat{no $sdc \in \mathcal{S}$ has an untraced clock}{
  $\mathcal{S}' \leftarrow \emptyset$\;
  \ForEach{$sdc \in \mathcal{S}$}{
    trace untraced clocks under $sdc$\;
    $V \leftarrow \{sdc\}$\;
    \ForEach{clock-control cell on the traced paths}{
      expand $V$: \texttt{set\_case\_analysis} for each control value, or no constraint\;
    }
    \ForEach{$v \in V$}{
      trace untraced clocks under $v$\;
      add \texttt{create\_generated\_clock}\;
    }
    $\mathcal{S}' \leftarrow \mathcal{S}' \cup V$\;
  }
  $\mathcal{S} \leftarrow \mathcal{S}'$\;
}
\ForEach{$sdc \in \mathcal{S}$}{
  add \texttt{set\_clock\_groups}\;
  \Indpp
  \hspace{0.3em}-- exclusive: input clocks of unconstrained control cells\;
  \hspace{0.3em}-- asynchronous: clocks derived from different primary clocks\;

  \Indmm
}
add remaining constraints\;
\Return $\mathcal{S}$\;
\end{algorithm}

\subsection{Design Specification Generation}\label{sec3.B}

Each SDC is parsed into a structured clock description containing four categories: primary clocks, generated clocks, clock groups, and clock-control information. Each category contains one or more entries, each described by a set of attributes. For example, each generated-clock entry records the clock name, its master clock, and its frequency ratio to the master (e.g., divide-by-2), while each clock-group entry records clocks declared asynchronous or exclusive.

The clock-control category includes the control-signal name and the clock selected for each control value. The operating mode is named after the selected clock (e.g., \texttt{scan\_clk} corresponds to scan mode). Because the SDC does not explicitly provide the RTL control-signal name or the clock selected by each control value, we record them during SDC generation at each clock-control cell.

The attributes of each entry are inserted into sentence templates defined for each category to generate specification statements. An LLM then rewrites each statement in multiple forms to increase linguistic diversity while preserving its meaning. Since real specifications are lengthy and scatter clock-related information across sections, we randomly insert the generated clock-related sections among non-clock sections extracted from 33 public specifications.

\subsection{Defect Injection into Clock Constraints}\label{sec3.C}
For defect injection, we define a set of mutations for each of the eight clock constraints, 58 in total. A mutation either assigns an incorrect value to one of the constraint arguments, removes a required constraint, or adds an unnecessary one. Each mutation is applied individually to an error-free SDC, and the resulting SDC is retained only if the SDC sanity check reports SDC constraint errors rather than parsing errors. Since a design yields multiple SDCs, the same mutation may recur across them with the same sanity-check result; we therefore group such SDCs within each design and select one per group.

We further construct multi-defect SDCs by combining two or three mutations that produce an SDC constraint error on the same error-free SDC. One defect may mask errors caused by another until it is repaired; e.g., an incorrect clock definition can hide errors along its clock path.

\subsection{Repair History Generation}\label{sec3.D}
To generate golden repair histories for SFT, we run the proposed agent with GPT-5.4~\cite{gpt5.4}, which is faster and uses fewer output tokens than Claude Sonnet 5~\cite{claude5} (\cref{tab:llm_comparison}), on each error case. The agent is instructed to resolve the SDC constraint errors while keeping the constraints consistent with the specification, within 40 iterations per repair. During generation, malformed calls (invalid format, tool, or arguments) and calls inconsistent with the log (referencing unavailable objects or repeating previous calls) are rejected and resampled. 

Each repair history is validated in two steps: the SDC sanity check verifies that all original errors are resolved without new ones, and the resulting SDC is compared with the reference SDC for consistency with the specification. Each constraint that mismatches the reference SDC is counted as inconsistent, while equivalent constraints written differently are treated as identical. 
For \texttt{set\_disable\_timing}, disabling a different arc is accepted if it breaks the same clock loop, whereas disabling an arc unrelated to the loop is counted as a mismatch. 
Repair histories failing either validation are discarded.

\section{LLM Training}\label{sec4}

We select Qwen3-8B~\cite{qwen8b} as the base model. An 8B model can be trained and deployed on a single GPU, which suits on-premise use, and untrained Qwen3 repairs more SDCs than Ministral3 of the same size (\cref{tab:llm_comparison}). We fine-tune it to reproduce the tool calls in the golden repair histories from \cref{sec3}. The loss is computed only over tokens generated by the LLM; tokens corresponding to agent inputs and tool outputs are masked out.

SFT substantially improves the agent's ability to eliminate SDC constraint errors, but specification-consistent repair remains challenging (\cref{sec5.A}). A specification-inconsistent repair can arise for two reasons: the agent may modify the SDC before obtaining sufficient information, or it may obtain the necessary information but write incorrect constraints.

We therefore further train the LLM with reinforcement learning (RL). During training, the reference SDC allows us to count inconsistent constraints in the generated SDC and incorporate them into the reward.

\subsection{Group-Relative Advantage Estimation}\label{sec4.A}

\begin{figure}[t]
    \centering
    \includegraphics[scale=0.8]{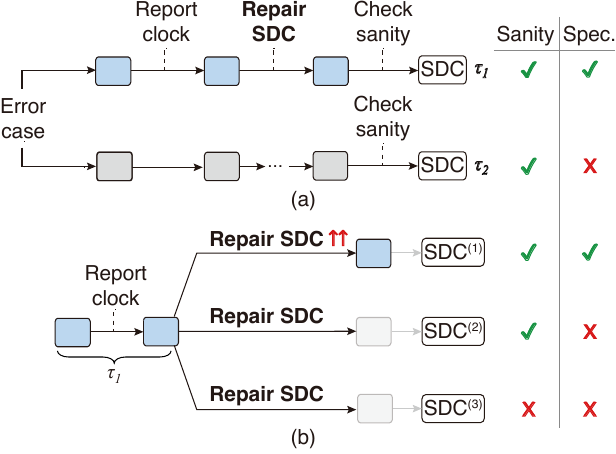}
    \caption{Advantage estimation: (a) history advantage, and (b) SDC-repair advantage.}
    \label{fig4}
\end{figure}

Each token generated by the LLM is weighted by an advantage that determines whether its probability should be increased or decreased. We compute each advantage relative to other repair histories generated from the same error case~\cite{back}.
As illustrated in \cref{fig4}, two advantages are defined to address two failure modes: the history advantage encourages sufficient investigation before modifying the SDC, while the SDC-repair advantage, assigned to each \texttt{repair\_sdc} call, encourages more accurate SDC modifications.

\subsubsection{History Advantage}\label{sec4.A.1}

For each error case not used for SFT, we run the current LLM policy $N$ times from the same defective SDC $S^0$ to generate repair histories $\tau_1,\dots,\tau_N$. Let $S_i$ denote the SDC produced by $\tau_i$. We evaluate an SDC $S$ as:
\begin{equation}\label{eq}
Q(S) = s(S) + \frac{2}{d(S)+2},
\end{equation}
where $s(S)\in\{0,1\}$ indicates whether $S$ passes the sanity check and $d(S)$ is the number of SDC constraints inconsistent with the specification (detailed in \cref{sec3.D}). The first term ensures that any SDC passing the sanity check receives a higher \(Q\) than one that fails it, while the second term gives a higher score to SDCs with fewer inconsistent constraints.

The reward of $\tau_i$ is $R_i = Q(S_i) + \lambda c_i$, where
$c_i{=}1$ if $S_i$ passes the sanity check with no inconsistent constraint and 0 otherwise; $\lambda$ enlarges the gap between
complete and nearly complete repairs.
The history advantage is then:
\begin{equation}\label{eq:traj_adv}
A_i^{\mathrm{hist}}
=
R_i - \frac{1}{N-1}\sum_{j\neq i} R_j.
\end{equation}

\subsubsection{SDC-Repair Advantage}\label{sec4.A.2}

The history advantage assigns the same value to all tool calls in
$\tau_i$ and therefore cannot distinguish the quality of individual
\texttt{repair\_sdc} calls. To evaluate the SDC modification itself, we compare alternative repairs generated from the same log.

For each \texttt{repair\_sdc} call $y_{i,t}$ in $\tau_i$, we return to the log immediately before $y_{i,t}$, force the agent to choose \texttt{repair\_sdc}, and sample $M-1$ alternative repair calls, which together with
the original call form $M$ candidate repairs. Let $\delta^{(m)}_{i,t}$ be the change in $Q$ caused by the $m$-th candidate, where $m{=}1$ is $y_{i,t}$. The SDC-repair advantage is defined as:
\begin{equation}
A^{\mathrm{rep}}_{i,t} = \delta^{(1)}_{i,t}
   - \frac{1}{M-1}\sum_{m\neq 1}\delta^{(m)}_{i,t}.
\end{equation}

\subsection{Policy Optimization}\label{sec4.B}
We refer to the LLM output at each iteration, i.e., a thought and a
tool call, as a step. The two advantages are combined into the
advantage of the $t$-th step in $\tau_i$:
\begin{equation}\label{eq:step_adv}
A^{\mathrm{step}}_{i,t} = A_i^{\mathrm{hist}}
   + \beta_r A^{\mathrm{rep}}_{i,t},
\end{equation}
where $A^{\mathrm{rep}}_{i,t}{=}0$ for steps that do not call
\texttt{repair\_sdc}, and $\beta_r$ balances the two terms.

We initialize $\pi_\theta$ from the LLM trained with SFT and optimize it with the
clipped proximal policy optimization objective~\cite{ppo}, using $A^{\mathrm{step}}_{i,t}$ as
the advantage of all tokens in $y_{i,t}$, i.e., the thought, the
selected tool, and its arguments. Agent inputs and tool outputs are masked out as in SFT. To limit deviation from the SFT
policy, a Kullback--Leibler penalty toward it is added with coefficient $\beta$.

\section{Experimental Results}\label{sec5}

For training, we select 49 GitHub Verilog designs with diverse clock structures: 80\% have multiple primary clocks, 51\% generated clocks, and 43\% clock multiplexers. After synthesis~\cite{dc} with a 14nm library~\cite{saed14}, we generate 413 error-free SDCs (\cref{sec3.A}) and 391 specifications (\cref{sec3.B}). From the defective SDCs, we sample 2,017 error cases covering all 58 mutations and observed constraint-error types, using 1,717 for SFT and the remaining 300 for RL.

Qwen3-8B~\cite{qwen8b} is fine-tuned with LoRA ($r{=}16$, $\alpha{=}32$) on all attention and MLP projections for 3 epochs (learning rate 2e-4, batch size 4, sequence length 32K). RL is performed on 300 reserved error cases for up to 30 updates, each using 10 cases with $N{=}8$ repair histories per case and $M{=}4$ candidate repairs per \texttt{repair\_sdc} call (learning rate 5e-5, 2 optimizer steps per update, $\lambda{=}1.0$, $\beta_r{=}0.5$, $\beta{=}0.3$). SFT runs on a single A100 80GB GPU and RL on a single H100 94GB GPU.

We evaluate the agent on five designs from a held-out open-source SoC~\cite{corevmcu} (\cref{tab:test_design}), with its documents merged into a single specification. Starting from the initial RTL SDC, engineers update the SDC wherever the synthesis flow requires, e.g., after hierarchy changes, DFT insertion, and block-level SDC integration, to obtain a defect-free and spec-consistent SDC for the netlist at each step. Defects are then injected by intentionally mis-updating the SDC at these steps, each confirmed to cause SDC constraint errors in the sanity check~\cite{pt}. This yields 75 SDCs with 1 defect, covering 18 SDC error codes, and 24 with 2--3 defects, for 99 in total.

\begin{table}[t]
\centering
\caption{Benchmark Designs from~\cite{corevmcu}}
\label{tab:test_design}
\footnotesize
\setlength{\tabcolsep}{4pt}
\renewcommand{\arraystretch}{1.0}
\begin{tabular}{l|cccc|cc}
\toprule
\multirow{3}{*}{Design}
&        &        &       & Max.      & \multicolumn{2}{c}{\#SDCs} \\
\cline{6-7}
& \multirow{2}{*}{\begin{tabular}[c]{@{}c@{}}\#Primary\\ clocks\end{tabular}}
& \multirow{2}{*}{\begin{tabular}[c]{@{}c@{}}\#Gen.\\ clocks\end{tabular}}
& \multirow{2}{*}{\begin{tabular}[c]{@{}c@{}}\#Clock\\ muxes\end{tabular}}
& \multirow{2}{*}{\begin{tabular}[c]{@{}c@{}} mux\\ depth\end{tabular}}
& With 1 & With 2--3 \\
& & & & & defect & defects \\
\hline
Clock generator & 3 & 3 & 6 & 1 & 25 & 5 \\
SPI master      & 2 & 1 & 4 & 2 & 15 & 0 \\
I2S interface   & 4 & 3 & 6 & 3 & 22 & 2 \\
SDIO interface  & 2 & 2 & 0 & 0 & 7  & 7 \\
PWM timer       & 2 & 1 & 1 & 0 & 6  & 10 \\

\hline
Total         &   &   &   &   & 75 & 24 \\
\bottomrule
\end{tabular}
\end{table}

\begin{table*}[t]
\centering
\caption{Evaluation of the Proposed Agent with Different LLMs (Averaged over Five Runs)}
\label{tab:llm_comparison}
\footnotesize
\setlength{\tabcolsep}{5pt}
\renewcommand{\arraystretch}{1.05}
\setlength{\aboverulesep}{0.15ex}   %
\setlength{\belowrulesep}{0.3ex}    %

\begin{tabular}{ll cc cc cc cccc}
\toprule
& & \multicolumn{6}{c}{\#Repaired SDCs}
  & \multicolumn{4}{c}{Avg. per SDC} \\
\cmidrule(lr){3-8}\cmidrule(lr){9-12}
& & \multicolumn{2}{c}{With 1 defect (75)}
  & \multicolumn{2}{c}{With 2--3 defects (24)}
  & \multicolumn{2}{c}{Total (99)}
  & \#Iter- & \multicolumn{2}{c}{Tokens} & LLM \\
\cmidrule(lr){3-4}\cmidrule(lr){5-6}\cmidrule(lr){7-8}\cmidrule(lr){10-11}
& LLM & Sanity & + Spec. & Sanity & + Spec. & Sanity & + Spec.
  & ations & In & Out & time (s) \\
\midrule
\multirow{2}{*}{Commercial}
& GPT-5.4 & 67 & 53 & 21 & 12 & 88 & 65 & 14.5 & 190K & 2.4K & 29 \\
& Claude Sonnet 5 & 75 & 67 & 24 & 13 & 99 & 80 & 12.2 & 182K & 17K & 177 \\
\midrule
\multirow{4}{*}{\begin{tabular}[c]{@{}l@{}}Open-source\\ (untrained)\end{tabular}}
& Ministral3-8B & 21 & 4 & 1 & 0 & 22 & 4 & 31.3 & 557K & 27K & 435 \\
& Ministral3-14B & 27 & 9 & 7 & 1 & 34 & 10 & 27.4 & 399K & 21K & 512 \\
& Qwen3-8B & 27 & 8 & 6 & 2 & 33 & 10 & 24.8 & 353K & 42K & 770 \\
& Qwen3-14B & 43 & 24 & 11 & 2 & 54 & 26 & 19.3 & 238K & 31K & 467 \\
\midrule
Proposed
& Qwen3-8B + SFT/RL & 66 & 60 & 18 & 12 & 84 & 72 & 14.0 & 149K & 3.8K & 71 \\
\bottomrule
\end{tabular}
\end{table*}

\begin{table}[t]
\centering
\caption{Quality of Generated Training Data}
\label{tab:data_quality}
\footnotesize
\setlength{\tabcolsep}{2pt}
\renewcommand{\arraystretch}{1.15}
\begin{tabular}{l|c|c|c|c|c|c}
\toprule
\multirow{3}{*}{Design}
& \multicolumn{3}{c|}{From RTL by LLM~\cite{LLM4SDC}}
& \multicolumn{3}{c}{From netlist (Proposed)} \\
\cline{2-7}
& \multirow{2}{*}{\#SDCs}
& \multirow{2}{*}{\begin{tabular}[c]{@{}c@{}}Sanity\\ + Spec.\end{tabular}}
& \multirow{2}{*}{\begin{tabular}[c]{@{}c@{}}Runtime\\ (s/SDC)\end{tabular}}
& \multirow{2}{*}{\#SDCs}
& \multirow{2}{*}{\begin{tabular}[c]{@{}c@{}}Sanity\\ + Spec.\end{tabular}}
& \multirow{2}{*}{\begin{tabular}[c]{@{}c@{}}Runtime\\ (s/SDC)\end{tabular}} \\
& & & & & & \\
\hline
Clock & 10 & 0 & 112.1 & 162 & 162 & 13.3 \\
SPI   & 10 & 0 & 88.7  & 81  & 81  & 10.4 \\
I2S   & 10 & 2 & 88.6  & 729 & 729 & 3.6  \\
SDIO  & 10 & 0 & 119.8 & 1   & 1   & 2.2  \\
PWM   & 10 & 3 & 42.4  & 4   & 4   & 28.4 \\
\bottomrule
\end{tabular}
\end{table}

\subsection{Agent Design with Different LLMs}\label{sec5.A}

We replace only the LLM of the agent in \cref{fig2:agent}, keeping its inputs, tools, and harness unchanged, and compare two commercial LLMs, GPT-5.4~\cite{gpt5.4} and Claude Sonnet 5~\cite{claude5}, with four untrained open-source LLMs, Qwen3~\cite{qwen8b, qwen14b} and Ministral3~\cite{ministral8b, ministral14b}, each in 8B and 14B versions.

Each LLM is run five times on every SDC in \cref{tab:test_design} (temperature 1.0), with a limit of 40 iterations per run; runs exceeding the limit count as failures. We report the average number of SDCs that pass the sanity check (Sanity) and that also satisfy the specification (+ Spec.), together with the average iterations, tokens, and LLM inference time per SDC. Specification consistency is checked by comparing each repaired SDC with the defect-free and spec-consistent SDC, and inconsistent cases are further reviewed by an expert. Open-source LLMs run on a single A100 (8B) or H100 (14B) GPU, and commercial LLMs are accessed through their APIs. Netlist loading and tool execution are excluded from the runtime, as they take negligible time compared with LLM inference.

As shown in \cref{tab:llm_comparison}, the untrained LLMs rarely satisfy both checks (at most 26 of 99 SDCs): Ministral3 often generates invalid constraint options, and Qwen3 repeatedly edits the SDC instead of diagnosing the cause with STA queries. GPT-5.4 and Claude Sonnet 5 pass the sanity check for 88 and 99 SDCs, but only 65 and 80 also satisfy the specification; e.g., when a generated clock has no valid path to its master, they may replace the master instead of tracing the path.

The agent with the proposed LLM satisfies both checks for 72 SDCs, compared with 10 for untrained Qwen3-8B, as it localizes faulty constraints with STA queries and checks the specification before editing the SDC. This exceeds GPT-5.4 (65), which generated its SFT repair histories, and approaches Claude Sonnet 5 (80) at less than half its runtime (71~s vs.~177~s). On SDCs with 2--3 defects, it matches GPT-5.4 (12 each) with fewer sanity passes (18 vs.~21).

\subsection{Assessment of Training-Data Generation}\label{sec5.B}

To examine whether error-free SDCs consistent with their netlists and specifications can be obtained from RTL, we compare SDC generation from the netlist (proposed) with SDC generation from RTL as in~\cite{LLM4SDC}, which extracts clock information from RTL using Verilog parsers~\cite{pyverilog,pyslang} and uses GPT-5.4~\cite{gpt5.4} with RAG (eight constraint-specific documents, 8.3K tokens) to generate specifications and constraints. Both flows target clock constraints in \cref{tab1}.

Since SDC generation from RTL precedes synthesis, we perform ten runs per design, synthesize the RTL with each generated SDC, and check SDC sanity against the resulting netlist~\cite{pt}. The proposed flow enumerates SDCs from the input netlist in a single run; they are error-free and specification-consistent by construction, which we confirm with the same checks. For both flows, specification consistency is verified manually, and runtime excludes synthesis.

Only 5 of 50 SDCs generated from RTL pass both checks (\cref{tab:data_quality}); the failing SDCs use invalid command syntax or options, or leave sequential elements without valid clocks. 
In contrast, a single run of the proposed flow generates 1--729 SDCs per design, and all 977 SDCs pass both checks.
Each usable SDC thus takes about 900~s when generated from RTL but about 6~s from the netlist (4,516~s for 5 vs.~5,737~s for 977). Although the number of enumerated SDCs grows exponentially with clock-control cells, the enumeration is used only for training-data generation, not by the agent.

\subsection{Assessment of Training Strategy}\label{sec5.C}
\Cref{tab:ablation} compares three configurations on the 99 SDCs in \cref{tab:test_design}: (1) the untrained Qwen3-8B, (2) Qwen3-8B with SFT, and (3) Qwen3-8B with SFT and RL. Each stage is added on top of the previous one, so the gap between adjacent columns isolates the contribution of that stage.

After SFT, the agent more often identifies the responsible constraint before editing, with STA-query calls increasing from 20.1\% to 66.9\%. As a result, the number of SDCs passing the sanity check increases from 33 to 82, and that of SDCs also satisfying the specification from 10 to 63. However, 19 of these 82 repairs still violate the specification.

RL further increases the SDCs satisfying the specification from 63 to 72, while those passing the sanity check change only from 82 to 84. Thus, repairs that pass the sanity check but violate the specification decrease from 19 to 12, and the average number of iterations further decreases to 14.0. This indicates that RL teaches the agent to favor specification-consistent repairs over merely clearing errors.

\begin{table}[t]
\centering
\caption{Ablation on Training Stages (Averaged over Five Runs)}
\label{tab:ablation}
\footnotesize
\setlength{\tabcolsep}{5pt}
\renewcommand{\arraystretch}{1.15}
\begin{tabular}{l|c|c|c}
\toprule
Metric
& Qwen3-8B
& + SFT
& + RL \\
\hline
\#Repaired SDCs (Sanity) & 33 & 82 & 84\\
\#Repaired SDCs (Sanity + Spec.) & 10 & 63 & 72\\
Avg. \#iterations & 24.8 & 16.9 & 14.0\\
\bottomrule
\end{tabular}
\end{table}

\section{Conclusion}\label{sec6}
We have presented an LLM-driven agent that repairs clock constraints after synthesis by querying the design with STA commands, searching the design specification, and modifying the SDC. Qwen3-8B has been trained in two stages: SFT on golden repair histories generated through a netlist-based data-generation flow that guarantees consistency among the netlist, SDC, and specification by construction, followed by RL with history- and SDC-repair- advantages to favor specification-consistent repairs. On 99 SDCs from a held-out SoC, the agent with the trained LLM has repaired 84 to pass the SDC sanity check and 72 to also satisfy the specifications, exceeding the same agent driven by GPT-5.4 (65) and approaching Claude Sonnet 5 (80).

Beyond SDC constraint errors, future work will address constraints that pass the sanity check yet deviate from the specification, as well as timing violations reported after analysis. The agent will trace the netlist and RTL and consult the specification to determine whether each violation is genuine or spurious, then repair the constraints accordingly.


\end{document}